\documentclass[10pt,twocolumn,letterpaper]{article}

\usepackage[pagenumbers]{cvpr} % To force page numbers, e.g. for an arXiv version

\definecolor{cvprblue}{rgb}{0.21,0.49,0.74}
\usepackage[pagebackref,breaklinks,colorlinks,allcolors=cvprblue]{hyperref}
\usepackage{booktabs}
\usepackage{algorithm}
\usepackage{algorithmic}
\usepackage{times}
\usepackage{subcaption}
\usepackage{amsmath}
\usepackage{multirow}
\usepackage{tabularx}
\usepackage{xcolor}
\usepackage{textcomp}
\usepackage[T1]{fontenc}
\usepackage{tikz}
\usetikzlibrary{arrows.meta,positioning,fit,backgrounds}

\def\confName{CVPR}
\def\confYear{2027}

\title{Every Stop Counts, Even the Illegal Ones: Passenger Demand from Bus CCTV and Telematics in Nairobi and Kigali}

\author{Nthenya Kyatha\\
University of Massachusetts Amherst\\
{\tt\small mkyatha@umass.edu}
\and
Jay Taneja\\
University of Massachusetts Amherst\\
{\tt\small jtaneja@umass.edu}
}

\begin{document}
\maketitle

\begin{abstract}
Transit agencies in rapidly urbanising sub-Saharan African (SSA) cities plan routes, fleets and schedules with almost no stop-level demand data. We convert the security CCTV and telematics already fitted to modern electric buses into a stop-indexed measurement instrument. DOORFUSE verifies each doorway boarding and alighting through a crowd-adaptive fusion of five behavioural and spatial signals and attributes verified events to telematics-derived stop episodes. It then classifies every episode against a published stop inventory as a legal stop or an illegal roadside stop, and flags exchanges made while the vehicle is moving. On in-service footage from four bus designs in Nairobi and Kigali, DOORFUSE cuts entry MAE by 84\% and exit MAE by 88\% on held-out clips over a strong tracking baseline, raising F1 to 0.92 for entries and 0.93 for exits. It also reveals recurrent ridership at illegal roadside stops that official stop lists do not record. The pipeline performs no identity recognition and outputs only counts, and it is designed to comply with Kenyan and Rwandan data-protection law. It gives low-resource agencies a practical path to demand data from infrastructure they already own.
\end{abstract}

% ============================================================
\section{Introduction}
\label{intro}
% ============================================================

Bus networks underpin urban mobility across sub-Saharan Africa (SSA), the world's fastest-urbanising region, where the urban share of the population is projected to rise from 38\% to 57\% by 2050 \cite{un2019wup}. Cities such as Nairobi and Kigali combine rapid growth, low private-vehicle ownership and heavy reliance on buses. Yet the agencies and operators that plan these networks rarely know where and when passengers board and alight \cite{roccoditorrepadula2024ml}. Demand data is usually limited to trip aggregates or fare totals. Its spatial distribution, and in particular the share served by roadside pickups outside mapped stops, remains unmeasured. Even basic route and stop mapping in the region has relied on crowd-sourcing \cite{williams2015matatu}.

The gap reflects a lack of practical methods, not a lack of interest. Manual ride checks are costly and infrequent. Automated fare collection (AFC) captures only boardings and must infer alightings from behavioural assumptions that rarely hold in this setting. Door-mounted automated passenger counters (APCs) are seldom cost-effective to retrofit across mixed fleets. Electrification and security requirements, however, have put CCTV and telematics (GPS, wheel speed, traction current, battery voltage, energy) on a growing share of buses. This work asks whether that existing infrastructure can be repurposed for stop-level demand measurement.

Operational security footage is a hard input for computer vision. Cameras are mounted at oblique angles, video is heavily compressed and switches between colour and infrared, and doorways are crowded at peak hours. Conductors and touts occupy the doorway alongside passengers. Under these conditions, line-crossing counters built on modern trackers systematically overcount, and the error is largest at the crowded stops and peak periods that matter most for planning.

This paper introduces DOORFUSE, a door-aware system that converts bus CCTV and telematics into stop-level boarding and alighting profiles. DOORFUSE avoids end-to-end learning because annotated trip-level ground truth is scarce and operators need counts they can audit. It adds four explicit, independently ablatable mechanisms to a standard detection and tracking backbone: (i)~door-state gating, (ii)~head-assisted ghost injection, (iii)~crowd-adaptive multi-signal fusion, and (iv)~behavioural non-passenger filtering. Verified events are attributed to stop episodes segmented from telematics (wheel speed, traction current, battery voltage, energy). Each episode is matched to a published stop inventory and classified as a legal stop or an illegal roadside stop. Events made while the bus is moving are kept as rolling exchanges.

We evaluate DOORFUSE on 29 in-service clips from four bus designs in two cities, in colour and infrared, across the service day. On held-out clips, and against a YOLOv12 + BoT-SORT/ReID baseline, DOORFUSE reduces entry mean absolute error (MAE) by 84\% (10.43 to 1.71) and exit MAE by 88\% (14.14 to 1.71). Held-out F1 rises from 0.67 to 0.92 for entries and from 0.61 to 0.93 for exits. Failure-mode-stratified ablations attribute the gains to specific mechanisms. A multi-day deployment in Kigali demonstrates the full video-to-stop chain. It shows recurrent boarding and alighting at illegal roadside locations and a small number of exchanges in motion, neither of which appears in official stop lists.

Our main contributions are as follows.
\begin{enumerate}
\item An auditable measurement pipeline that uses existing bus CCTV and telematics to count boardings and alightings in two SSA cities and to produce stop-level profiles in Kigali. Every stop episode is classified as a legal or an illegal roadside stop, and exchanges made while the bus is moving are kept as rolling exchanges, revealing ridership that planners could not previously measure.

\item A privacy-preserving measurement protocol designed with the operator. The system performs no identity recognition, discards embeddings after tracking and outputs only aggregate counts. It is designed to comply with the Kenya Data Protection Act, 2019 and Rwanda Law N\textdegree~058/2021.

\item Four doorway mechanisms that target deployment failure modes absent from benchmarks: door-state gating, head-assisted ghost injection, crowd-adaptive multi-signal fusion and behavioural non-passenger filtering. Each is validated by a targeted ablation.

\item An evaluation on uncontrolled operational footage from two cities and four bus designs, with an 84--88\% reduction in MAE on held-out clips over a strong tracking baseline. To our knowledge, this is also the first joint per-stop demand and stop-compliance measurement for an SSA bus fleet, built only on existing operator infrastructure.
\end{enumerate}
% ============================================================
\section{Related Work}
\label{relatedwork}
% ============================================================

\subsection{Measuring Transit Demand}

Conventional approaches to ridership estimation, including manual tallies, AFC, smart-card logs and APCs, face significant limitations in SSA. Manual counts are accurate but episodic and labour-intensive. AFC systems capture boardings efficiently but infer alightings and origin--destination (OD) flows from behavioural assumptions, such as symmetric return trips, that may not hold where travel is informal and flexible \cite{jafari2021AFC}. APCs are reliable on instrumented vehicles, but their deployment and maintenance costs limit them to a small share of diverse fleets \cite{liu2021APC,zalewski2019survey}.

Alternative sources such as RFID, Bluetooth, mobile phone traces and GIS fusion broaden spatial coverage, but introduce biases from device ownership and sampling \cite{gonzalez2020RFID,kong2021GISIC,larijani2015Mobile,ozbay2017BT}. Field studies of IoT-based counting report the same cost--coverage trade-offs \cite{Mccarthy2024}, and surveys highlight the lack of scalable, stop-level measurement where it is most needed \cite{Darsena2024}. Outside the AI literature, transport-planning and development research shows that SSA's semi-formal transit networks largely operate beyond formal data systems. This has driven participatory and crowd-sourced mapping of routes and stops, reframing informal service as legitimate ridership rather than statistical noise \cite{williams2015matatu,klopp2015politics}.

Our approach needs no user devices, fare interactions or specialised hardware. It attributes alightings and stops directly rather than through behavioural assumptions.

\subsection{Vision-Based Counting on Vehicles}

Vision-based counting detects and tracks individuals passing through a designated doorway region. Detector-plus-tracker pipelines, including the SORT and ByteTrack families, provide robust online association without end-to-end learning \cite{Aharon2022BoTSORT,zhang2022bytetrack,radovan2024review,mccarthy2025onbus}. Appearance-based re-identification (ReID) models such as OSNet further support matching across frames \cite{Zhou2019OSNet}. Privacy-preserving implementations have been proposed, mostly at fixed stops, and remain less explored on moving vehicles \cite{ghaziamin2024privacy}. Identity stability still degrades under the conditions most common in SSA: crowded doorways, heavily compressed low-resolution video, and frequent switches between colour and infrared. These fragment tracks and weaken appearance cues. Crowd detection studies show that heads remain visible under heavy occlusion \cite{shao2018crowdhuman}, which motivates our combined body-and-head detection. Vision--language models such as CLIP, OWL-ViT and Grounding DINO offer open-vocabulary recognition \cite{radford2021clip,minderer2022owlvit,liu2023groundingdino}. Their lack of frame-to-frame identity stability limits them to offline annotation rather than online counting.

\subsection{Context and Multimodal Alignment}

Associating video events with vehicle state (moving or stopped), door status and location removes broad classes of systematic error and enables stop-level attribution. Detection and tracking have been studied extensively. Door state as a primary control signal, and stop segmentation from telematics, have received far less attention. Both are central to our approach.

\subsection{Positioning}

The novelty of this work lies in the domain and the measurement problem, not in the detector or tracker. Stop-level boarding and alighting data does not exist for any bus network in SSA, for the reasons above, so planners work from trip aggregates and fare totals. Where riders actually board, as opposed to where the stop inventory says they do, has remained unmeasured. Roadside exchanges outside mapped stops are treated as informal noise because no instrument has been able to count them. We show that this measurement is practical. The sensors are already fitted to modern electric buses for other reasons. What was missing was the doorway reasoning and telematics attribution needed to turn security footage into a demand instrument. This makes illegal roadside ridership and in-motion exchanges measurable categories rather than anecdotes.
% ============================================================
\section{DOORFUSE: Design and Implementation}
\label{design_impl}
% ============================================================

\subsection{Deployment Setting}

The deployment was carried out with an electric-bus operator serving Nairobi and Kigali. Kigali buses generally have two doors, a front entrance and a mid-bus exit, each covered by a dedicated door-facing camera. Nairobi buses have a single front door for both boarding and alighting, monitored by one bidirectional camera. Camera height, angle and field of view vary by vehicle design. The video is operator-grade security footage, with glare, low-light infrared or monochrome modes, motion blur, heavy compression artefacts, overlay graphics and occasional dropped frames. Telematics streams (GPS, wheel speed, traction current, battery voltage, energy) are recorded asynchronously, each with its own clock.

\subsection{Doorway Failure Modes}

Operational analysis identified three recurrent sources of counting error at the doorway.
Closed-door false positives (FM1) arise when passengers queuing or standing near closed doors trigger line-crossing rules and produce spurious entries or exits.
Open-door fragmentation (FM2) arises when crowding at busy stops causes detection dropouts, track fragmentation and identity switches, which lead to duplicate or missed counts.
Persistent non-passengers (FM3) are conductors, touts and loiterers who cross the doorway repeatedly. They are distinguished from passengers by behaviour rather than appearance, so appearance-based models cannot reliably filter them.

\subsection{Requirements}

Stakeholder consultations established five requirements for a deployable system.
(R1) Accurate counting in crowded, dynamic doorways, robust to occlusion and erratic movement.
(R2) Reliable exclusion of non-passengers (staff, touts, loiterers) without discarding legitimate riders.
(R3) Attribution of each event to the correct stop, including informal roadside exchanges, despite noisy GPS and stop-and-go traffic.
(R4) Minimal deployment cost, using only existing CCTV and telematics, with no hardware changes or per-fleet architectural changes.
(R5) Auditability and privacy: per-event metadata for review, no identity recognition, and only aggregate counts as output.

\subsection{Pipeline Overview}

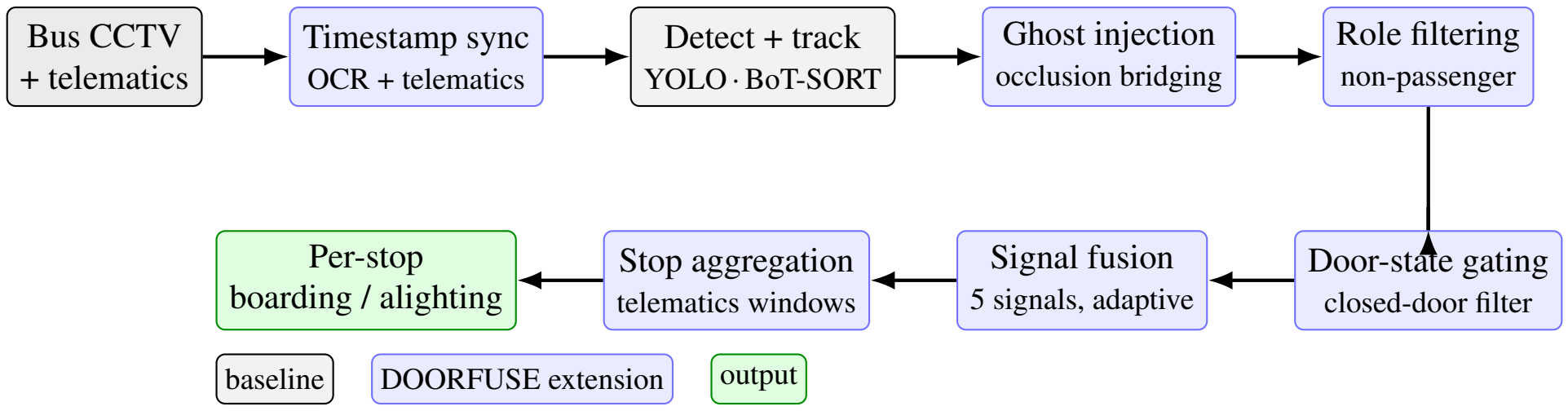
\begin{figure*}[t]
\centering
\footnotesize
\begin{tikzpicture}[
  node distance=6mm and 7mm,
  base/.style={draw, rounded corners=2pt, minimum height=8mm,
               align=center, inner sep=3pt, font=\footnotesize, fill=black!5},
  ext/.style={draw, rounded corners=2pt, minimum height=8mm, align=center,
              inner sep=3pt, font=\footnotesize, fill=blue!8, draw=blue!55},
  outp/.style={draw, rounded corners=2pt, minimum height=8mm, align=center,
              inner sep=3pt, font=\footnotesize, fill=green!12, draw=green!55!black},
  io/.style={draw, rounded corners=2pt, minimum height=8mm, align=center,
             inner sep=3pt, font=\footnotesize, fill=black!8},
  ar/.style={-{Latex[length=2mm]}, thick}]
 
% Row 1
\node[io]  (inp)  {Bus CCTV\\+ telematics};
\node[ext, right=of inp]  (sync) {Timestamp sync\\{\scriptsize OCR + telematics}};
\node[base, right=of sync] (det)  {Detect + track\\{\scriptsize YOLO\,·\,BoT-SORT}};
\node[ext, right=of det]  (ghost){Ghost injection\\{\scriptsize occlusion bridging}};
\node[ext, right=of ghost](role) {Role filtering\\{\scriptsize non-passenger}};
 
% Row 2 (right -> left underneath)
\node[ext, below=10mm of role] (gate) {Door-state gating\\{\scriptsize closed-door filter}};
\node[ext, left=of gate]  (fuse) {Signal fusion\\{\scriptsize 5 signals, adaptive}};
\node[ext, left=of fuse]  (agg)  {Stop aggregation\\{\scriptsize telematics windows}};
\node[outp, left=of agg]   (res)  {Per-stop\\boarding / alighting};
 
\draw[ar] (inp)  -- (sync);
\draw[ar] (sync) -- (det);
\draw[ar] (det)  -- (ghost);
\draw[ar] (ghost)-- (role);
\draw[ar] (role.south) |- (gate.north);   % wrap down to row 2
\draw[ar] (gate) -- (fuse);
\draw[ar] (fuse) -- (agg);
\draw[ar] (agg)  -- (res);
 
% legend
\node[base, minimum height=4mm, inner sep=2pt, font=\scriptsize,
      below=8mm of res.west, anchor=west] (l1) {baseline};
\node[ext, minimum height=4mm, inner sep=2pt, font=\scriptsize,
      right=3mm of l1] (l2) {DOORFUSE extension};
\node[outp, minimum height=4mm, inner sep=2pt, font=\scriptsize,
      right=3mm of l2] (l3) {output};
\end{tikzpicture}
\caption{DOORFUSE pipeline. Grey = baseline (YOLOv12 + BoT-SORT/ReID +
ROI line-crossing), blue = DOORFUSE extensions, green = output.
Row~1 (left$\rightarrow$right): inputs, temporal sync,
detection and tracking, occlusion-bridging ghost injection, and
behavioural role filtering. Row~2 (right$\rightarrow$left): door-state
gating, crowd-adaptive multi-signal fusion, telematics-windowed
stop aggregation, and per-stop counts.}
\label{fig:pipeline}
\end{figure*}

DOORFUSE is a sequential streaming pipeline (Figure~\ref{fig:pipeline}).
Temporal synchronisation aligns video and telematics by reading on-frame timestamps with OCR.
Trajectory formation detects bodies and heads (YOLOv12), estimates keypoints (YOLO-Pose) and tracks individuals (BoT-SORT with OSNet ReID). Head-assisted ghost injection bridges occlusions.
Behavioural filtering then removes non-passengers before any crossing is considered.
Door-state gating restricts candidate crossings to intervals when the door is open.
Multi-signal fusion scores each crossing from several behavioural and spatial cues.
Stop-level aggregation assigns verified boardings and alightings to stop episodes derived from telematics.

\subsection{Door-State Gating (FM1)}

To prevent closed-door false positives, DOORFUSE monitors the door state with a lightweight YOLOv12-nano classifier applied to every frame. Its predictions are smoothed over a confidence-weighted four-frame window, and hysteresis prevents rapid toggling on ambiguous frames. Boarding and alighting events are considered only while the door is verified open. A 15-frame ($\sim$0.5\,s) grace period keeps tracks already in the doorway eligible as the door closes, so legitimate final crossings are not lost.

\subsection{Head-Assisted Ghost Injection (FM2)}

In crowds, full-body detections can disappear under severe occlusion while the passenger's head remains visible. When a track is lost near the counting line, DOORFUSE matches unassigned head detections to lost tracks with the Hungarian algorithm, within 120\,px. Each matched head receives a synthetic body box. Its size follows the body-to-head ratio learned for that track while both were visible, or $2\times$ head width and $5\times$ head height by default. The ghost starts at a per-camera confidence (0.4--0.85) that decays by 0.01 per frame to a floor of 0.25, so a long-ghosted track cannot pose as a confident detection. Ghosts persist for at most 90 frames ($\sim$3\,s). When a real detection reappears close to a ghost, it inherits the ghost's counting state.

\subsection{Crowd-Adaptive Multi-Signal Fusion (FM2, R1)}

Geometric line-crossing alone is insufficient in crowded doorways, where passengers hesitate and oscillate and staff move back and forth. DOORFUSE scores each candidate crossing $e$ by combining five complementary cues:
\begin{equation}
\mathrm{Score}(e) = \sum_i w_i \, s_i(e), \qquad s_i(e) \in [-1, 1],
\label{eq:fusion}
\end{equation}
where positive scores indicate boarding and negative scores alighting. The cues are trajectory displacement (depth of penetration past the counting line), motion velocity (sustained directional movement), pose orientation (shoulder-based body orientation), biometric anchoring (head detection continuity) and path consistency (direct versus meandering trajectory). The default weights $w=(0.30, 0.15, 0.25, 0.20, 0.10)$, in that order, were selected by grid search to maximise event-level F1 on the development set, and are adjusted per camera placement. The geometric crossing fixes the direction, and the score decides whether to accept it. With typical thresholds, a crossing is accepted when $|\mathrm{Score}| > 0.40$ and the track has spent a minimum number of frames in the door region (three by default, fewer when a head is detected). Shorter tracks are accepted when $|\mathrm{Score}| > 0.55$, or above 0.48 when a head is detected. Crossings below these bars are not counted at the line, but the track can still be counted by the rescue step when it ends (Section~\ref{sec:impl}).

As crowd density rises, shoulder keypoints become unreliable because detections overlap. DOORFUSE therefore adapts the weights to the near-door density $d$. A degradation factor $\gamma(d) = \min(0.6, 0.06d)$ reduces the weight of orientation, and that of motion by half as much. The freed weight goes mostly to biometric evidence (80\%) and the rest to trajectory (Table~\ref{tab:crowdweights}). This keeps classification robust under heavy crowding, where pose-based methods typically fail.

\begin{table}[t]
\centering
\small
\caption{Crowd-adaptive signal weights vs.\ near-door density $d$ (rounded to two decimals).}
\label{tab:crowdweights}
\begin{tabular}{lccccc}
\toprule
Density & $w_\text{traj}$ & $w_\text{mot}$ & $w_\text{ori}$ &
$w_\text{bio}$ & $w_\text{con}$ \\
\midrule
Empty ($d{=}0$)    & 0.30 & 0.15 & 0.25 & 0.20 & 0.10 \\
Moderate ($d{=}6$) & 0.32 & 0.12 & 0.16 & 0.29 & 0.10 \\
Heavy ($d{=}10$)   & 0.34 & 0.10 & 0.10 & 0.36 & 0.10 \\
\bottomrule
\end{tabular}
\end{table}

\subsection{Behavioural Non-Passenger Filtering (FM3, R2)}

Appearance alone cannot separate non-passengers from riders in crowded doorways, so DOORFUSE classifies each track from its behaviour. Three detectors feed one classifier. A staff detector estimates whether a track faces sideways from shoulder width relative to body width. It confirms staff when over 95\% of observed frames are side-facing, or over about 80\% when the track also paces near the line and stays within 80\,px of its starting position. A dwell detector scores time in the door region (100--300 frames, set per camera), re-entries (three or more), engagement with nearby people and activity (movement in over 30\% of recent frames). It confirms a tout or loiterer when this score reaches 0.75. A round-trip detector flags tracks that cross the line in opposite directions within 60\,s while moving less than 60\,px. The classifier fuses side-facing orientation, low displacement, dwell and round trips with weights 0.35, 0.30, 0.20 and 0.15, and blocks a track when the fused score exceeds 0.65. Displacement beyond 100\,px removes the displacement evidence and prevents staff confirmation, so passengers who walk through sideways are not blocked. Loiterers are handled conservatively. They are still counted if they cross the line, and are only excluded from rescue counting when they disappear without crossing.

\subsection{Stop-Level Aggregation (R3)}

Ridership is analysed at the stop level rather than as isolated door events. DOORFUSE aggregates verified boardings and alightings into stop windows derived from the synchronised telematics. Stop windows are segmented from wheel speed, traction current, battery voltage and energy, and GPS determines whether each window lies at a mapped stop or is an informal roadside pickup. This distinction matters because informal pickups are common in this setting. Each verified crossing is tagged with its stop window, which supports both per-stop and trip-level summaries. When GPS quality degrades, windows are still segmented but cannot be matched to a stop, so they are flagged for review. Section~\ref{sec:stopval} details segmentation, matching and attribution.

\subsection{Implementation Details}
\label{sec:impl}

DOORFUSE is implemented in Python with PyTorch and runs as a frame-by-frame streaming pipeline. Typical parameter values are listed in Table~\ref{tab:params}. Values are tuned per camera placement on the development split and released with the configurations to support auditability (R5). Person detection uses a fine-tuned YOLOv12m at a confidence threshold of 0.25 to maximise recall under occlusion, and later verification stages suppress the resulting false positives. Head detection and door-state classification use fine-tuned YOLOv12n models. Pose estimation uses only shoulder keypoints, with a threshold of 0.4. Tracking rejects implausible motion with an absolute teleport limit (80--120\,px, set per camera) and rolling-median displacement constraints. It also uses crowd-dependent motion allowances and a freeze-and-recovery mechanism for disrupted tracks. Guardrails prevent double counting. A track is counted at most once per direction and cannot be counted in the opposite direction within 900 frames. A second count in the same direction at the same location within 30 frames is rejected, and tracks that cross the line more than three times are ignored. A track that vanishes mid-crossing can still be counted by a rescue step when it shows strong, direct net movement near the door.

\begin{table}[t]
\centering
\footnotesize
\setlength{\tabcolsep}{4pt}
\caption{Typical DOORFUSE parameters. Per-camera values are tuned on the dev split.}
\label{tab:params}
\begin{tabularx}{\columnwidth}{@{}l >{\raggedright\arraybackslash}X l@{}}
\toprule
Component & Parameter & Value \\
\midrule
Fusion        & accept / fast-pass / with head       & 0.40\,/\,0.55\,/\,0.48 \\
Ghost inject  & association / persistence           & 120\,px\,/\,90\,fr. \\
Staff         & side ratio / anchor / displacement  & 0.95\,/\,80\,px\,/\,100\,px \\
Dwell         & stay / re-entry / activity / confirm & 100--300\,fr.\,/\,3\,/\,0.30\,/\,0.75 \\
Non-passenger & weights / block                     & 0.35, 0.30, 0.20, 0.15\,/\,0.65 \\
\bottomrule
\end{tabularx}
\end{table}
% ============================================================
\section{Experimental Setup}
\label{eval}
% ============================================================

\subsection{Data and Protocol}
\begin{figure}[t]
  \centering
  \includegraphics[width=\linewidth]{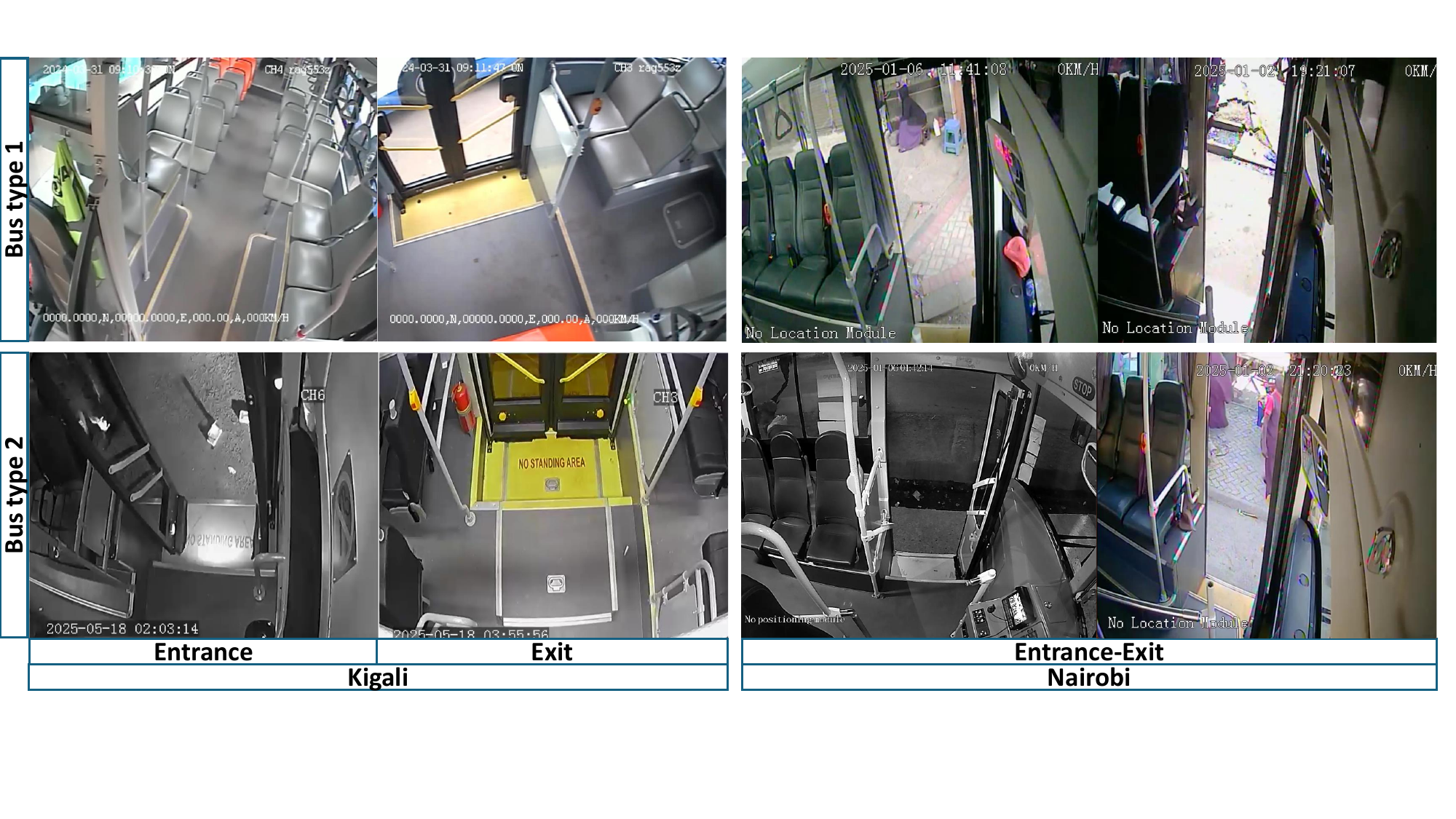}
  \caption{Representative CCTV frames from the four evaluated bus designs.
  Kigali (left): two dedicated door cameras (entrance + exit) per bus.
  Bus 1 operates in colour. Bus 2 operates primarily in IR/monochrome,
  the dominant night condition for this electric fleet.
  Nairobi (right): a single bidirectional door camera for both boarding
  and alighting. Overlaid date and time link videos to telematics.}
  \label{fig:bustypes}
\end{figure}

The evaluation uses 29 annotated CCTV clips from four bus designs (Figure~\ref{fig:bustypes}, Table~\ref{tab:dataset}). Twenty-five are used for trip-level counting, 18 for tuning and 7 held out. Four Nairobi Bus~3 clips are used only for the modality analysis (S5). Kigali buses have paired entrance and exit cameras, while Nairobi buses have a single front-door camera recording bidirectional passenger flows. Recordings span the service day, from around 04:00 to 23:00, under operational conditions: changing lighting environments, infrared night settings, motion blur, video compression artefacts, and occasional dropped frames. Each video is synchronised with telematics data. The dataset was intentionally curated to emphasise challenging rather than ideal boarding scenarios. These include diverse doorway layouts, fluctuating passenger densities (covering both peak and off-peak periods), transitions between colour and infrared imaging, queues behind closed doors, extended loitering in doorways, and frequent repeated crossings by conductors and touts. Ablation subsets specifically correspond to these operational regimes: rush-hour clips highlight occlusion and door crowding, while off-peak clips focus on increased staff and tout activity.

\begin{table}[t]
\centering
\footnotesize
\setlength{\tabcolsep}{4pt}
\caption{Evaluation clips, with ground-truth events (boardings plus alightings) in brackets.}
\label{tab:dataset}
\begin{tabular}{@{}lll c cc@{}}
\toprule
City & Bus & Camera & Dur./clip & Tuning & Held-out \\
\midrule
\multirow{4}{*}{Kigali}
 & \multirow{2}{*}{Bus 1} & Entrance & \multirow{2}{*}{1--4\,min} & 5 (101) & -- \\
 &                        & Exit     &  & 6 (8)   & -- \\
 & \multirow{2}{*}{Bus 2} & Entrance & \multirow{2}{*}{15\,min} & 2 (68)  & 2 (8) \\
 &                        & Exit     &  & 2 (41)  & 2 (31) \\
\midrule
\multirow{3}{*}{Nairobi}
 & Bus 1 & Entrance--Exit & 16\,min & 2 (59) & 2 (90) \\
 & Bus 2 & Entrance--Exit & 8/25\,min & 1 (14) & 1 (32) \\
 & Bus 3 & Entrance--Exit & 16\,min & --     & 4 (88), S5 only \\
\midrule
Total & & & & 18 (291) & 7 (161) + 4 (88) \\
\bottomrule
\end{tabular}
\end{table}

\paragraph{Ground truth and partitions.}Ground-truth boarding and alighting counts were produced in Roboflow and CVAT, and every initial annotation was independently reviewed by human experts. This produced trip-level ground truth for every clip. For stop-level analysis (Section~\ref{sec:stopval}), counts are derived from synchronised telematics and a published stop inventory \cite{busmaps2021kigali}. Tuning and held-out clips never overlap in time, although some are cut from the same recording. For example, short tuning segments of 1--4 minutes were cut from roughly 30-minute Kigali Bus~1 recordings. Tuning clips were used to adapt the vision modules (person and head detection, door-state classification, pose estimation and re-identification) and to tune the system parameters (fusion weights, behavioural thresholds and tracking parameters). Held-out clips were used only for final evaluation. All published visualisations are anonymised with face blurring.

\paragraph{Ablation subsets.}To isolate the impact of specific system components, the dataset was additionally partitioned into five overlapping subsets, each targeting a distinct operational challenge in passenger counting (see Table~\ref{tab:absets}). This design enables direct evaluation of each mechanism under the particular conditions it is intended to address.

\begin{table}[t]
\centering
\small
\caption{Ablation subsets. B/A = boarding/alighting counts. Sets
overlap, and durations are per-set totals.}
\label{tab:absets}
\begin{tabular}{llccc}
\toprule
Set & Target condition & Clips & Duration & B/A \\
\midrule
S1 & Door-state gating          & 7 & 48 min & 137/68 \\
S2 & Crowd density (dual det.)  & 6 & 52 min & 177/25 \\
S3 & Staff/tout/line-seating    & 8 & 67 min & 133/101 \\
S4 & Bidirectional traffic      & 7 & 71 min & 119/113 \\
S5 & Modality robustness        & 15 & 58 min & 198/136 \\
\bottomrule
\end{tabular}
\end{table}

\begin{figure}[t]
\centering
\begin{subfigure}{\linewidth}
  \includegraphics[width=\linewidth]{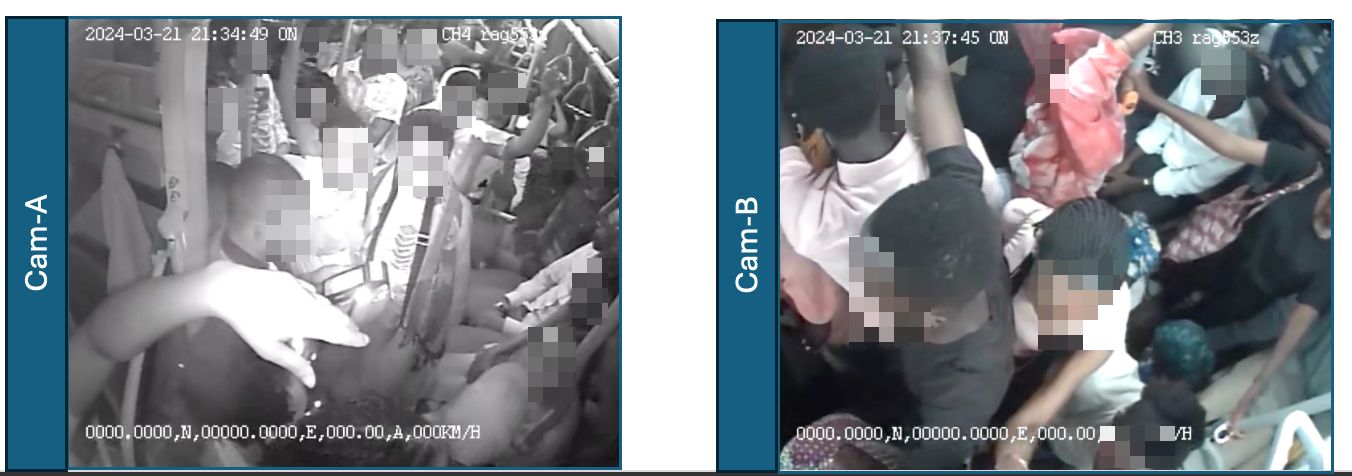}
  \caption{Rush-hour crowding at the doorway (IR and colour), the regime
  stressed by S1 and S2.}
\end{subfigure}\vspace{2pt}
\begin{subfigure}{\linewidth}
  \includegraphics[width=\linewidth]{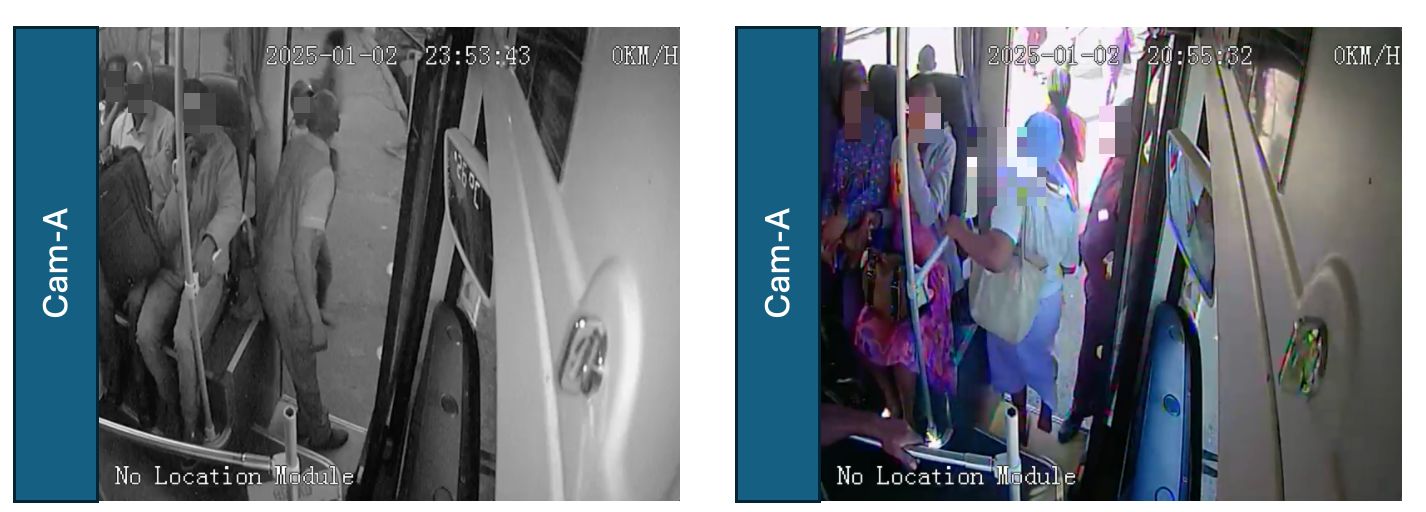}
  \caption{Nairobi single-door bidirectional traffic with doorway
  standing, the regime stressed by S3 and S4.}
\end{subfigure}\vspace{2pt}
\begin{subfigure}{\linewidth}
  \includegraphics[width=\linewidth]{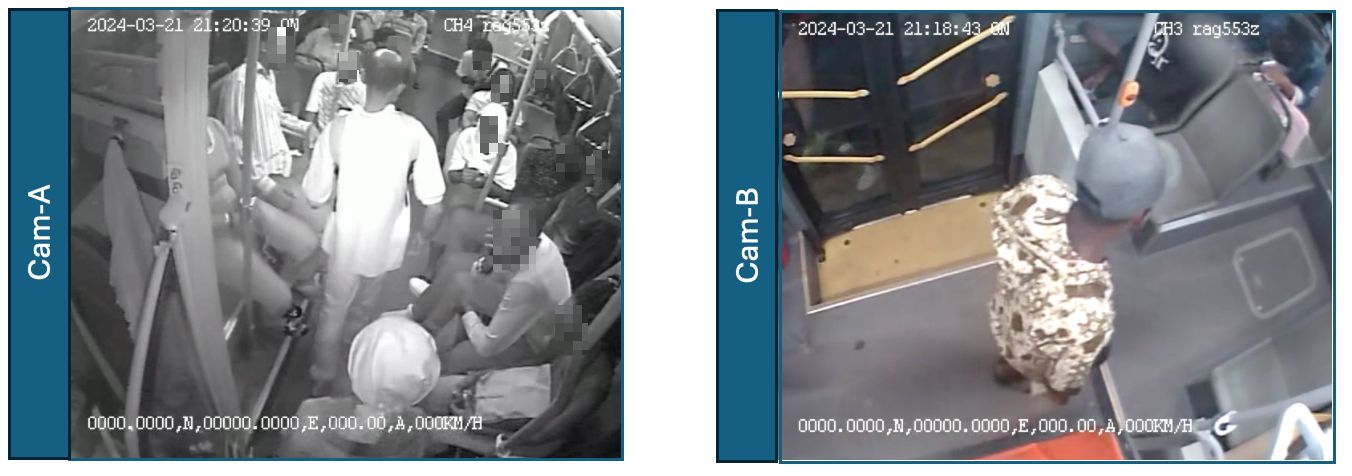}
  \caption{Off-peak operation under IR and colour modes. With (a) and
  (b), the colour vs.\ IR contrast spans the S5 regimes.}
\end{subfigure}
\caption{Operating conditions represented in the ablation subsets
(faces blurred). Overlaid timestamps link footage to telematics.}
\label{fig:conditions}
\end{figure}

\paragraph{Baseline and metrics.} Performance was benchmarked against a robust tracking baseline that integrates YOLOv12 detection with BoT-SORT tracking and re-identification, applying a five-frame minimum track duration as the counting criterion. As both methods employ an identical detection and tracking backbone, observed performance differences can be attributed specifically to the contribution of the proposed doorway reasoning mechanisms. For each video $v$, with predicted count $\hat{c}_v$ and ground truth $c_v$, we report $\mathrm{MAE} = \frac{1}{V}\sum_v |\hat{c}_v - c_v|$ and the total signed error $\sum_v (\hat{c}_v - c_v)$. The signed error shows any systematic bias towards over- or undercounting. Precision, recall and F1 are computed separately for boardings and alightings from per-clip counts. In each clip, the matched count is the smaller of the predicted and true counts. Precision divides the summed matched counts by the summed predictions, and recall divides them by the summed ground truth. Because they are count-based, these metrics do not check that individual events are matched.

% ============================================================
\section{Results}
\label{sec:results}
% ============================================================

\subsection{Trip-Level Counting}
\label{sec:triplevel}
Table~\ref{tab:main} reports trip-level counting on the tuning clips and on the held-out clips. On held-out clips, DOORFUSE reduces entry MAE from 10.43 to 1.71 and exit MAE from 14.14 to 1.71. The baseline overcounts there by $+73$ entries and $+81$ exits, while DOORFUSE undercounts slightly ($-6$ and $-4$), consistent with its verification-first design. The tuning clips show the same pattern. The gain comes from precision, which rises from 0.50 to 0.96 for held-out entries and from 0.46 to 0.95 for held-out exits. The baseline's recall is high only because it overcounts, and DOORFUSE gives up a little entry recall in exchange (1.00 to 0.88). Held-out F1 rises from 0.67 to 0.92 for entries and from 0.61 to 0.93 for exits. Gains are largest in Nairobi, where a single doorway carries bidirectional flow and frequent staff activity. Kigali's separate entrance and exit cameras are an easier setting, but DOORFUSE still improves every metric.

\begin{table*}[t]
\centering
\small
\caption{Trip-level counting. B = Baseline, D = DOORFUSE. Signed error
exposes systematic bias (positive = overcounting). Precision and recall are count-based (Section~\ref{sec:triplevel}). Nairobi Bus~3 is evaluated in S5 (Table~\ref{tab:modality}).}
\label{tab:main}
\begin{tabular}{llll cc cc cc cc cc}
\toprule
& & & & \multicolumn{2}{c}{MAE$\downarrow$}
& \multicolumn{2}{c}{Precision$\uparrow$}
& \multicolumn{2}{c}{Recall$\uparrow$}
& \multicolumn{2}{c}{F1$\uparrow$}
& \multicolumn{2}{c}{Signed Error} \\
\cmidrule(lr){5-6}\cmidrule(lr){7-8}\cmidrule(lr){9-10}\cmidrule(lr){11-12}\cmidrule(lr){13-14}
Clips & City & Mode & Cat. & B & D & B & D & B & D & B & D & B & D \\
\midrule
\multirow{6}{*}{Tuning (18)} & Nairobi (3) & B1+B2 & Entries & 8.33 & \textbf{1.67} & 0.58 & \textbf{0.91} & \textbf{1.00} & 0.94 & 0.73 & \textbf{0.93} & +25 & +1 \\
  &  &  & Exits & 10.33 & \textbf{2.33} & 0.56 & \textbf{0.97} & \textbf{1.00} & 0.85 & 0.72 & \textbf{0.90} & +31 & $-$5 \\
  & Kigali (15) & B1+B2 & Entries & 2.73 & \textbf{0.87} & 0.85 & \textbf{0.98} & 0.87 & \textbf{0.93} & 0.86 & \textbf{0.95} & +3 & $-$7 \\
  &  &  & Exits & 2.80 & \textbf{0.47} & 0.74 & \textbf{0.99} & 0.68 & \textbf{0.92} & 0.70 & \textbf{0.95} & $-$6 & $-$5 \\
  & Both & Total & Entries & 3.67 & \textbf{1.00} & 0.77 & \textbf{0.97} & 0.89 & \textbf{0.93} & 0.83 & \textbf{0.95} & +28 & $-$6 \\
  &  &  & Exits & 4.06 & \textbf{0.78} & 0.65 & \textbf{0.98} & 0.79 & \textbf{0.89} & 0.71 & \textbf{0.94} & +25 & $-$10 \\
\midrule
 \multirow{6}{*}{Held-out (7)} & Nairobi (3) & B1+B2 & Entries & 21.67 & \textbf{3.67} & 0.49 & \textbf{0.96} & \textbf{1.00} & 0.86 & 0.66 & \textbf{0.91} & +65 & $-$7 \\
  &  &  & Exits & 27.00 & \textbf{2.67} & 0.42 & \textbf{1.00} & \textbf{0.92} & 0.86 & 0.57 & \textbf{0.93} & +71 & $-$8 \\
  & Kigali (4) & B2 & Entries & 2.00 & \textbf{0.25} & 0.58 & \textbf{0.92} & \textbf{1.00} & \textbf{1.00} & 0.73 & \textbf{0.96} & +8 & +1 \\
  &  &  & Exits & 4.50 & \textbf{1.00} & 0.63 & \textbf{0.88} & 0.86 & \textbf{1.00} & 0.73 & \textbf{0.93} & +10 & +4 \\
  & Both & Total & Entries & 10.43 & \textbf{1.71} & 0.50 & \textbf{0.96} & \textbf{1.00} & 0.88 & 0.67 & \textbf{0.92} & +73 & $-$6 \\
  &  &  & Exits & 14.14 & \textbf{1.71} & 0.46 & \textbf{0.95} & 0.90 & \textbf{0.91} & 0.61 & \textbf{0.93} & +81 & $-$4 \\
\bottomrule
\end{tabular}
\end{table*}

\begin{figure}[t]
  \centering
  \includegraphics[width=\linewidth]{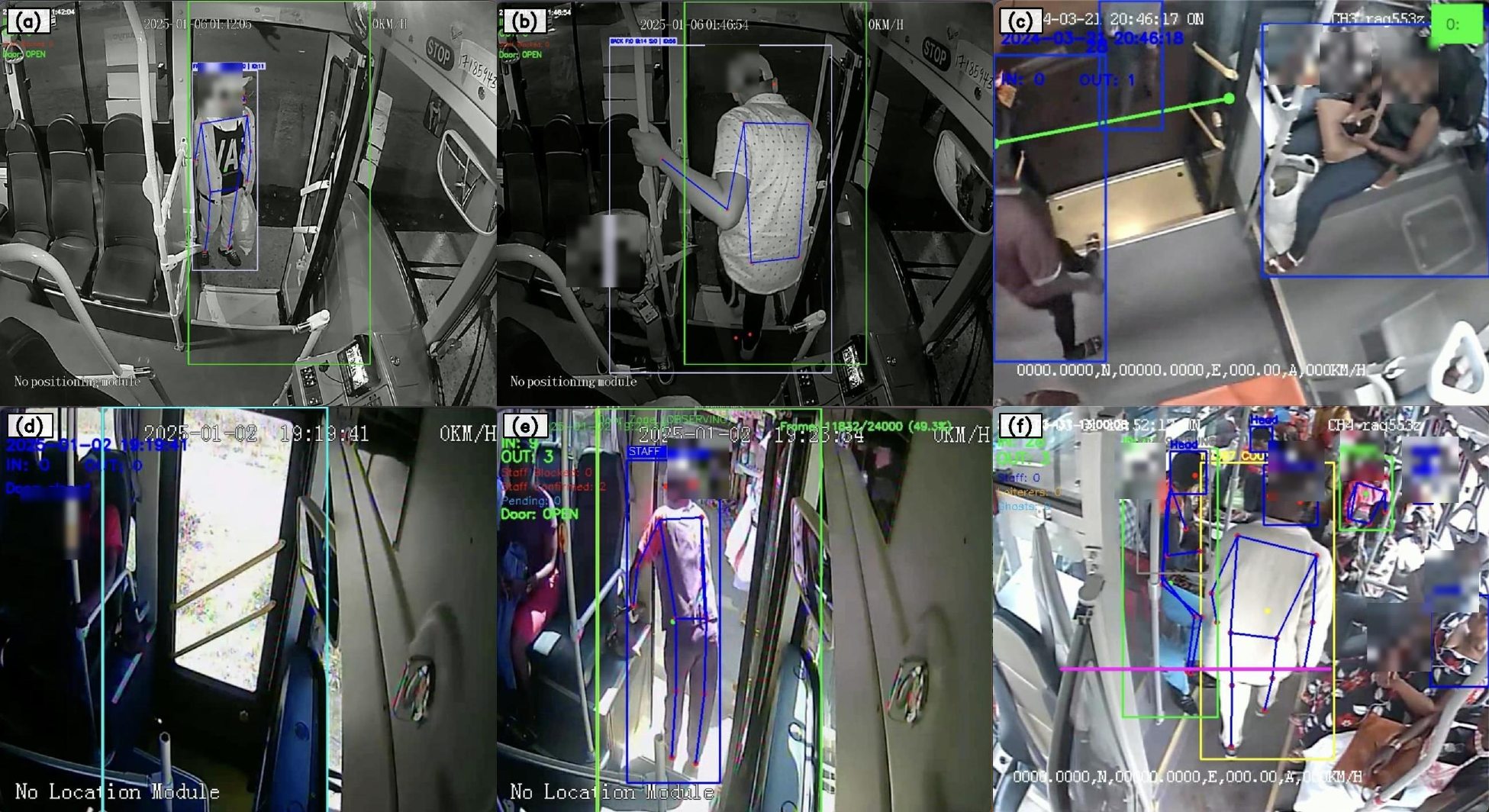}
    \caption{DOORFUSE outputs (faces blurred). (a) Fusion scores a
    boarding under IR. (b) The same passenger counted alighting.
    (c) Seated non-crossers are excluded. (d) Gating freezes counts while
    the door is closed. (e) A conductor is filtered out. (f) Head-assisted
    tracking through occlusion.}
  \label{fig:qualitative}
\end{figure}

\subsection{Ablations}
\label{sec:ablation}
The ablation study assesses the marginal contribution of each proposed component by adding each mechanism, one at a time, to the baseline. The subsets draw on all annotated clips, including tuning clips, so they measure what each mechanism contributes rather than held-out accuracy. Evaluation is conducted on targeted subsets, each constructed to accentuate the specific failure mode addressed by the corresponding mechanism (see Table~\ref{tab:ablation}). The final subset evaluates the full system under cross-modality transitions, capturing the most demanding operational scenario.

\begin{table}[t]
\centering
\footnotesize
\setlength{\tabcolsep}{3.5pt}
\caption{Marginal contribution of each mechanism over the baseline (B)
when added alone (+M), on its targeted stress subset.}
\label{tab:ablation}
\begin{tabular}{@{}l l cc cc cc@{}}
\toprule
& & \multicolumn{2}{c}{MAE$\downarrow$} & \multicolumn{2}{c}{F1$\uparrow$}
& \multicolumn{2}{c}{Signed err.} \\
\cmidrule(lr){3-4}\cmidrule(lr){5-6}\cmidrule(lr){7-8}
Mechanism & Cat. & B & +M & B & +M & B & +M \\
\midrule
S1 Door gating   & Entries & 4.86  & 2.71  & 0.88 & 0.93 & $-2$  & $-1$  \\
                 & Exits   & 6.71  & 4.00  & 0.66 & 0.78 & $+1$  & $-6$  \\
S2 Ghost inject. & Entries & 6.67  & 2.67  & 0.89 & 0.95 & $+2$  & $-12$ \\
                 & Exits   & 7.67  & 1.50  & 0.50 & 0.84 & $+42$ & $+7$  \\
S3 Non-pass. filter & Entries & 12.63 & 10.63 & 0.72 & 0.69 & $+99$ & $+7$  \\
                 & Exits   & 14.63 & 10.75 & 0.62 & 0.65 & $+105$& $+46$ \\
S4 Pose scoring  & Entries & 12.71 & 4.71  & 0.70 & 0.85 & $+61$ & $-19$ \\
                 & Exits   & 16.57 & 8.43  & 0.60 & 0.66 & $+66$ & $-55$ \\
\bottomrule
\end{tabular}
\end{table}

\paragraph{S1: Door-state gating.} In over-capacity rush-hour clips, standing passengers sway across the counting line as the vehicle moves. Restricting counting to confirmed open-door intervals reduces MAE by 40--44\% and lifts F1 by 5--12 points. Exits shift slightly towards undercounting ($-6$), because a few crossings completing after the door closes fall outside the grace period.

\paragraph{S2: Head-assisted ghost injection.} On the densest doorway crowds, where full-body detection drops out and tracks fragment, ghost injection yields the largest single-component gain: exit MAE falls 80\%, exit F1 rises from 0.50 to 0.84, and the baseline's $+42$ exit signed error from duplicate counts collapses to $+7$.

\paragraph{S3: Non-passenger filtering.} In off-peak clips with heavy conductor, tout, and hawker activity at the doorway, filtering removes 93\% of entry overcounting ($+99$ to $+7$) while displacement-based safeguards preserve legitimate passengers, confirming staff and tout crossings as the dominant false-entry source on Nairobi's single-door buses. The slight entry F1 dip is the cost of the displacement override (Section~\ref{sec:rationale}).

\paragraph{S4: Pose-based scoring.} In bidirectional traffic at the door, people often cross the line while turning or stepping aside, and trajectory alone accepts these as counts. Orientation evidence lowers the score of crossings whose pose contradicts their trajectory, so they are not accepted. This delivers the largest entry F1 gain ($+0.15$) and cuts entry MAE by 63\%. The signed error flips from over- to undercounting because these rejected crossings include some genuine ones, a deliberately conservative choice.

\begin{table}[t]
\centering
\footnotesize
\setlength{\tabcolsep}{3.5pt}
\caption{S5: full system across visual modalities.}
\label{tab:modality}
\begin{tabular}{llcccccc}
\toprule
& & \multicolumn{2}{c}{MAE$\downarrow$} & \multicolumn{2}{c}{F1$\uparrow$}
& \multicolumn{2}{c}{Signed error} \\
\cmidrule(lr){3-4}\cmidrule(lr){5-6}\cmidrule(lr){7-8}
Modality & Cat. & B & D & B & D & B & D \\
\midrule
Colour     & Entries& 1.20  & 0.60 & 0.95 & 0.97 & +2   & $-$3  \\
           & Exits& 4.00  & 1.00 & 0.79 & 0.96 & $-$20 & +1   \\
B\&W / IR  & Entries& 4.50  & 1.67 & 0.85 & 0.95 & $-$7  & $-$8  \\
           & Exits& 4.00  & 0.67 & 0.71 & 0.94 & +8   & $-$4  \\
Mod. shift & Entries& 21.25 & 3.50 & 0.67 & 0.92 & +85  & $-$41 \\
           & Exits& 26.50 & 2.50 & 0.54 & 0.92 & +106 & $-$8  \\
\bottomrule
\end{tabular}
\end{table}

\paragraph{S5: Modality robustness.} This subset spans daytime colour (5 clips), night IR/monochrome (6 clips) and mid-clip transitions (the 4 Nairobi Bus~3 clips). Transitions are the baseline's hardest regime, with a combined $+191$ signed error from fragmentation. The full system holds F1 at 0.94--0.97 within stable modalities and at 0.92 through transitions, where it cuts MAE by 83--91\% as crowd-adaptive weighting shifts reliance away from degraded pose cues (Table~\ref{tab:modality}).

As each of the four mechanisms targets near-orthogonal failure modes (temporal false positives, occlusion fragmentation, non-passenger activity, and directional ambiguity), the full system (Table~\ref{tab:main}) outperforms any single component. Accuracy on operational footage is therefore limited by doorway behaviour rather than detector quality.

\begin{figure*}[t]
\centering
\includegraphics[width=\textwidth]{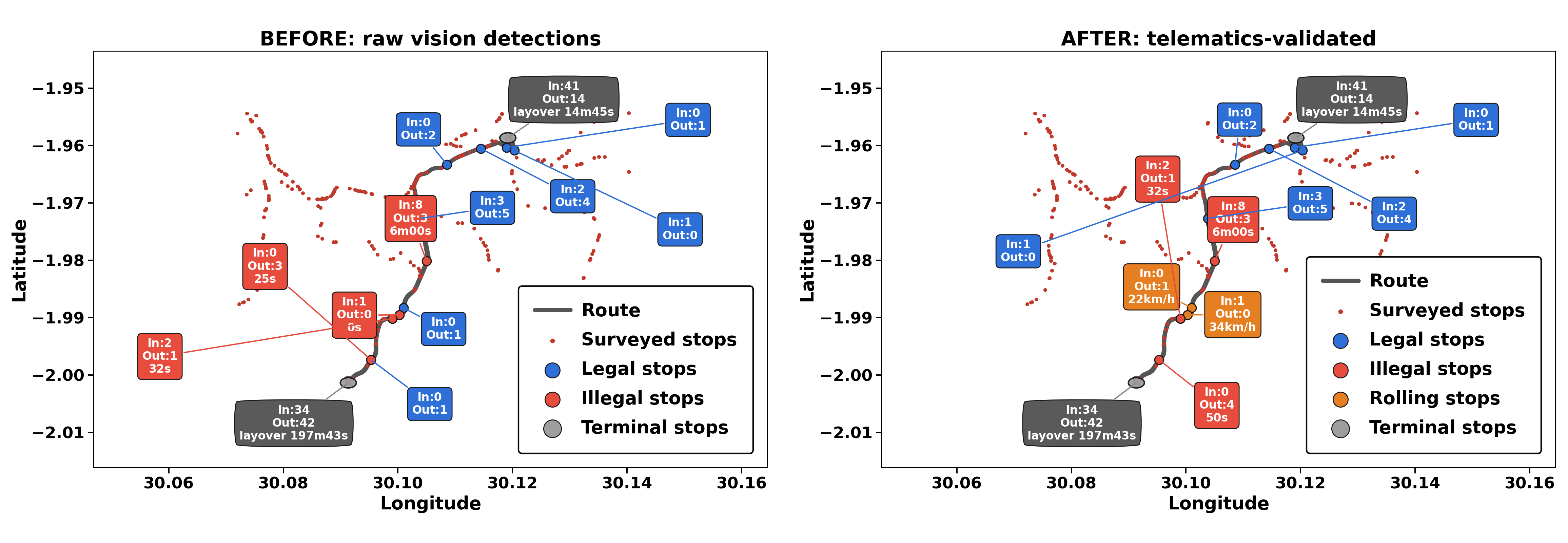}
\caption{Stop attribution for the day-one evening service in Kigali.
Left: door events at their raw GPS positions scatter between stops.
Right: events stamped in motion are snapped to the bracketing stop
episode, and unresolved events remain rolling exchanges (orange, with
wheel speed). Blue: legal stops. Red: illegal roadside stops with dwell.
Grey: terminal layovers. Small red dots: mapped stops. Labels give
boardings (In) and alightings (Out).}
\label{fig:beforeafter}
\end{figure*}

\subsection{Stop-Level Demand and Stop Compliance}
\label{sec:stopval}
Trip-level totals establish accuracy, but agencies act on stop-level
attribution. We therefore demonstrate the complete video-to-stop
chain on revenue-service data from one Kigali bus over two service
days ten days apart. The first is an evening service (15:00 to 22:00) and
the second a full day (04:00 to 20:00). The homeward evening peak is
profiled stop by stop.

\begin{figure}[t]
\centering
\includegraphics[width=\linewidth]{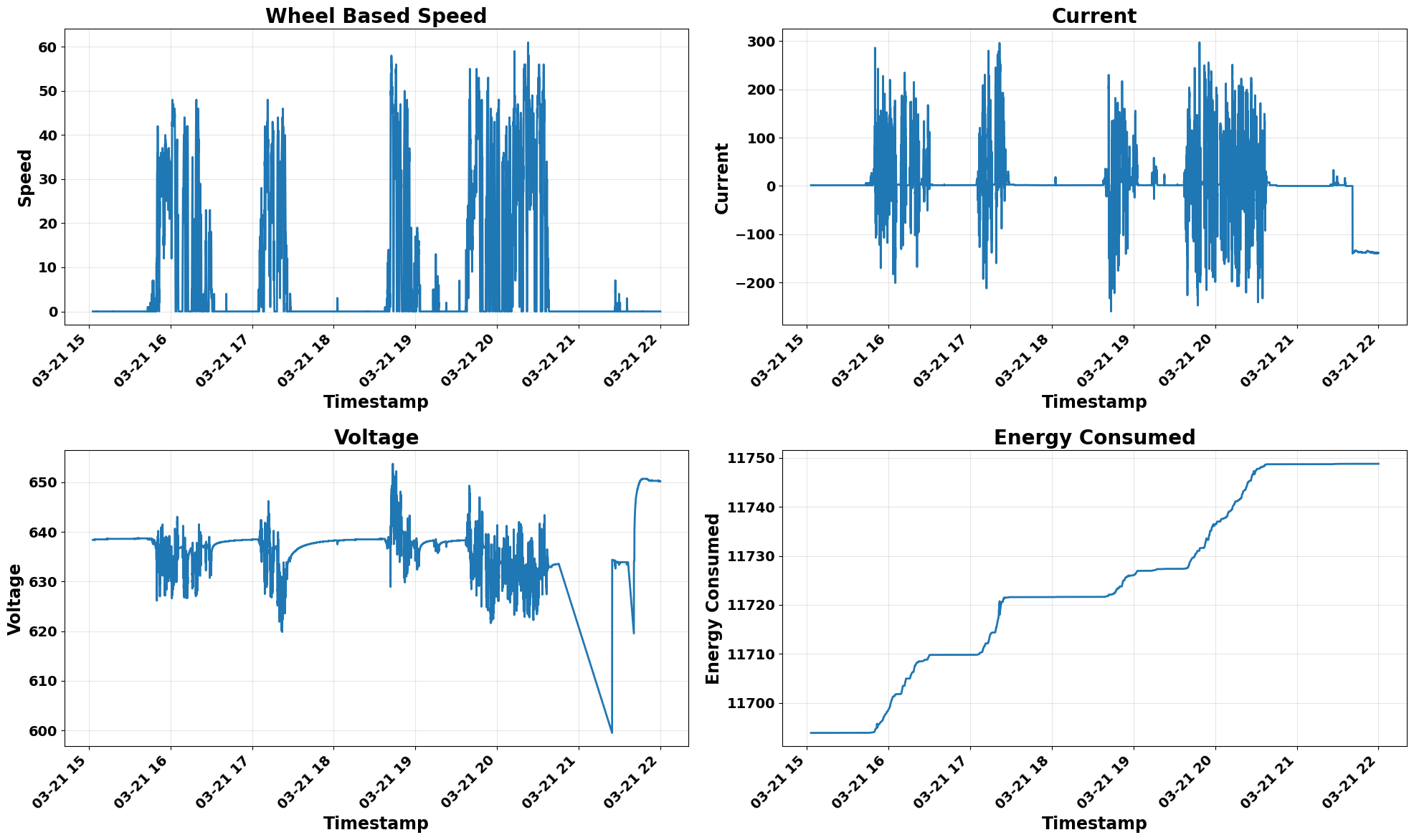}
\caption{Day-one telematics. Near-zero speed, current and energy change
mark stop episodes. Negative current after 21:30 marks depot charging.}
\label{fig:telematics}
\end{figure}

\paragraph{Telematics stop segmentation.} Stop episodes are segmented from four synchronised telematics channels: wheel-based speed, traction current, battery voltage and cumulative
energy. An episode is a contiguous near-zero-speed interval, corroborated by near-zero current and flat energy, with brief gaps merged (Figure~\ref{fig:telematics}). Terminal episodes, identified by route-end position and, off service, by the charging signature, are labelled separately so extended layovers do not distort demand metrics.

\begin{figure}[t]
\centering
\includegraphics[width=\linewidth]{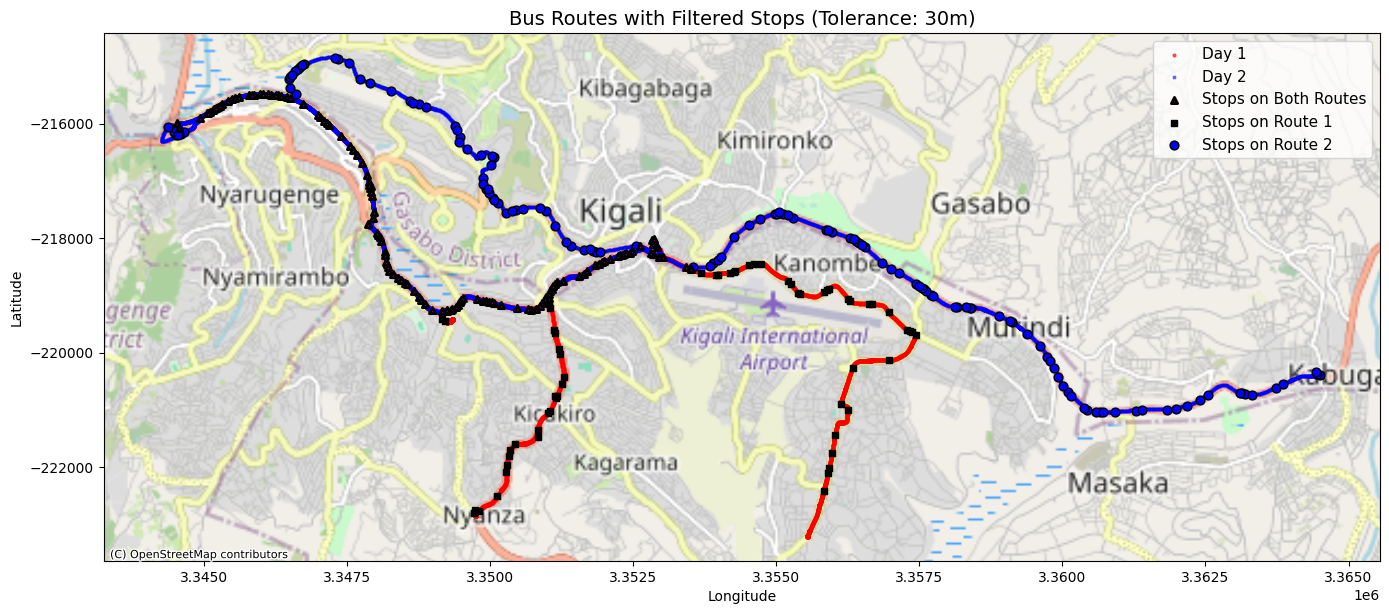}
\caption{GPS traces for the two service days against the Kigali stop
inventory \cite{busmaps2021kigali}.}
\label{fig:routestops}
\end{figure}

\paragraph{Stop matching.} Episodes are geolocated against the published Kigali GTFS inventory \cite{busmaps2021kigali}. Per day
and route variant, the inventory is filtered to stops within 30\,m of
that day's GPS trace. For the two Kigali Bus 1 days shown, 130 stops are
shared, with 60 and 132 unique to each day's variant. Each episode is
matched to its nearest mapped stop by haversine distance: episodes
within 50\,m are legal stops, and dwells beyond that radius with
verified passenger activity are illegal roadside stops. Dwells without
activity (signals, congestion) are excluded from demand profiles. Passenger
activity during such a dwell still makes it illegal, because activity, not
cause, determines the label.

\paragraph{Fusing door events to stop episodes.} Verified events carry OCR-extracted wall-clock timestamps, while
telematics log on an independent UTC clock. The two-hour local offset
was validated against vehicle state: under correct alignment,
$\sim$86\% of events coincide with wheel speed below 2\,km/h, against
61\% otherwise. Events join the nearest telematics fix. Events in
logging gaps at a parked vehicle inherit the parked location, and the
remaining gap events are interpolated and flagged.

\paragraph{Telematics-validated attribution.} Raw GPS stamping alone scatters some events between stops
(Figure~\ref{fig:beforeafter}, left). Events recorded in motion are therefore reassigned to the nearest
stop episode within a short temporal window. Unmatched events are
retained as rolling exchanges with their instantaneous wheel speed.
Figure~\ref{fig:beforeafter} shows the correction for the day-one
evening service: mid-link counts consolidate at their stops, and two
residual cases emerge as genuine rolling exchanges at 22 and 34\,km/h.

\paragraph{Stop-level findings.} The profiles reveal patterns invisible to the official inventory.
Boardings concentrate at termini, and en-route demand splits between legal
and illegal locations. Recurrent illegal stops serve volumes comparable
to nearby mapped stops, sometimes with extended dwells. A small
number of exchanges occur in motion. Because volumes fluctuate by day
type and route variant, we emphasise these persistent patterns over
single-day totals (Figure~\ref{fig:beforeafter}). Telematics cheaply
enumerates the full population of stop events, video supplies the demand
labels, and their fusion yields the per-stop demand, compliance, and
safety metrics that scheduling, stop formalisation, and enforcement
require. Trip-level accuracy is established in
Section~\ref{sec:triplevel}. Attribution here is supported by the
alignment check, the before/after correction, and conservation of totals.
% ============================================================
\section{Discussion}
\label{disc_lims}
% ============================================================

\subsection{Design Choices}
\label{sec:rationale}

End-to-end learning was abandoned because 29 annotated clips cannot supervise a model across four camera geometries (Figure~\ref{fig:bustypes}), and its counts could not be explained to an operator (R5). Open-vocabulary detectors (OWL-ViT, Grounding DINO) labelled conductors adequately per frame, but unstable identities across frames limited them to offline annotation. Appearance-based staff filtering failed because conductors wear no consistent uniform, so the distinction is behavioural (FM3). Fixed fusion weights degraded in crowds as shoulder keypoints became unreliable, which motivated Table~\ref{tab:crowdweights}. We grid-searched the weights rather than learning them so that each count reports the signal that drove it (R5). Raw GPS stamping scattered counts between stops (Figure~\ref{fig:beforeafter}, left), which led to the telematics-validated attribution of Section~\ref{sec:stopval}. These choices have costs. The displacement override lowers entry F1 on S3 from 0.72 to 0.69 (Table~\ref{tab:ablation}). We accept this because undercounting riders harms a planning input more than admitting a few staff crossings. Colour-to-infrared transitions remain the weakest regime (Table~\ref{tab:modality}), and we did not add a modality-specific detector because it would add a separate model to train and maintain for every fleet (R4).

\subsection{Deployment}
\label{sec:deployment}

The protocol was designed with the operator before implementation. DOORFUSE performs no identity recognition, discards ReID embeddings when a track ends and outputs only aggregate counts. These measures are designed to be consistent with the Kenya Data Protection Act, 2019 \cite{kenya2019dpa} and Rwanda Law N\textdegree~058/2021 \cite{rwanda2021law}. Each count carries its gating state, fusion score and dominant signals, so operators can audit it before acting. The profiles support matching frequency to boarding peaks, prioritising stop investment and formalising recurrent illegal stops. Rolling exchanges give a safety indicator for driver coaching and enforcement. No extra hardware is needed, and the four designs required no architectural changes. Weights and thresholds are tuned per camera placement on the development split, and Nairobi Bus~3, which has no development clips, reuses the Bus~1 settings. We will release the code, per-design configurations and annotation protocol. The footage cannot be released under the data-sharing agreement.

\subsection{Limitations}
\label{sec:limitations}

Residual errors concentrate in extreme crowding ($>$12--15 people at the door), where head detection degrades. Stop-level attribution inherits GPS and clock error between closely spaced stops, and the demonstration covers one vehicle over two service days. The held-out set is small (7 clips, 161 events), and Kigali Bus~1 is represented only by tuning clips. Door polygons, counting lines and thresholds are set per camera placement, so configuration cost scales with the fleet. Evaluation covers one operator in two cities, and transfer to matatus has not been tested.
% ============================================================
\section{Conclusion}
\label{conc}
% ============================================================

Stop-level demand data is a key missing input for transit planning in rapidly urbanising SSA cities, even though buses already carry suitable sensors. DOORFUSE turns security CCTV and telematics into privacy-preserving, stop-indexed boarding and alighting profiles. Four doorway mechanisms reduce counting error on held-out clips by 84--88\% across two cities and four bus designs. In Kigali, DOORFUSE links each verified exchange to a telematics-derived stop episode, classifies it as a legal or illegal stop, and identifies exchanges made while the bus is moving. This yields ridership and safety data that official stop lists do not capture. Each mechanism can be ablated and every count can be audited, which public service planning requires. The method gives low-resource agencies a practical way to measure demand with infrastructure they already have.
% ============================================================
\section{Acknowledgments}
\label{ackn}

% ============================================================

We thank BasiGo for the partnership that made this work possible, including access to onboard CCTV and telematics from their Nairobi and Kigali fleets and the operational context that shaped the failure-mode analysis of Section~\ref{design_impl}. We thank our annotators for annotating the evaluation set and for the independent review that produced the trip-level ground truth used throughout Section~\ref{sec:results}. We also thank the maintainers of the BusMaps Kigali stop inventory \cite{busmaps2021kigali}, without which the legal versus illegal stop classification of Section~\ref{sec:stopval} would not have been possible.
{
    \small
    \bibliographystyle{ieeenat_fullname}
    \bibliography{main}
}

\end{document}